\documentclass[12pt]{article}
\usepackage{amssymb,mathtools}
\usepackage[thmmarks,amsmath]{ntheorem}
\usepackage{graphicx}
\usepackage{booktabs}
\usepackage[T1,OT1]{fontenc}
\usepackage{tikz}
\usetikzlibrary{arrows.meta,calc,positioning}
\usepackage{enumitem}
\setlist[enumerate]{itemsep=0pt,parsep=0pt,topsep=2pt}
\usepackage[hang,flushmargin]{footmisc}
\usepackage[font=footnotesize,skip=0pt,textfont=rm,labelfont=rm]{caption}
\usepackage{cite}
\usepackage{hyperref}
\hypersetup{
	colorlinks=true,linkcolor=blue,anchorcolor=blue,citecolor=blue,urlcolor=blue
}

{
	\theoremstyle{nonumberplain}
	\theoremheaderfont{\bfseries}
	\theorembodyfont{\normalfont}
	\theoremsymbol{\mbox{$\Box$}}
	\newtheorem{proof}{Proof}
}
\newtheorem{theorem}{Theorem}[section]

\newtheorem{lemma}{Lemma}[section]
\newtheorem{corollary}{Corollary}[section]

\usepackage[a4paper,margin=2.5cm]{geometry}
\begin{document}
	
	\title{\textbf{Recognizing $B_k$-EPG graphs and bipartite $d$-interval graphs}}
	\author{Bin Sun$^{1}$, Shou-Jun Xu$^{1}$, Yu Yang$^{2,\dagger}$\\
		{\rmfamily\small $^{1}$School of Mathematics and Statistics, Lanzhou University, Lanzhou 730000, China}\\
		{\rmfamily\small $^{2}$School of Mathematics and Statistics, Huaibei Normal University, Huaibei 235000, China}}
	\date{}
	\maketitle
	\renewcommand{\thefootnote}{\fnsymbol{footnote}}
	\footnotetext[2]{Corresponding author. E-mail address: yyang@chnu.edu.cn (Y. Yang).}

	\noindent\textbf{Abstract:} A $B_k$-EPG representation assigns to each vertex a grid path with at most $k$ bends, such that two distinct vertices are adjacent if and only if their paths share a grid edge. We prove that recognizing $B_k$-EPG graphs is NP-complete for every fixed $k\ge 3$, completing the complexity classification of $B_k$-EPG recognition for all fixed $k$. We also prove that, for every fixed $d\ge 2$, recognizing $d$-interval graphs is NP-complete even when restricted to bipartite graphs. This settles two questions raised by West and Shmoys in 1984 concerning the interval number of triangle-free graphs and the recognition of $d$-interval graphs of depth at most two. For $k=3$, we reduce from the problem of partitioning the vertex set of a graph into two sets that each induce a caterpillar forest. For $k\geq 4$, we establish a linear-time reduction from $d$-interval recognition on triangle-free graphs without isolated vertices to $B_k$-EPG recognition, where $d=1+\lfloor k/4\rfloor$. Finally, we prove that \textsc{Clique} is NP-complete and \textsc{Maximum Clique} is APX-hard even when an EPG representation is given in which every path has exactly three bends.
	
	

	\section{Introduction}
	
	\par A {\em grid path} is a simple path on a rectangular grid. A {\em bend} is a point where the path changes direction. An {\em Edge intersection graph of Paths on a Grid} (EPG graph) has one grid path for each vertex. Two distinct vertices are adjacent exactly when their paths share a grid edge~\cite{golumbic2009edge}. If every path has at most $k$ bends, this is a $B_k$-EPG representation of the graph.

	\par The $B_0$-EPG graphs are precisely the interval graphs, which can be recognized in linear time~\cite{booth1976testing}. Heldt et al.~\cite{heldt2014bend} proved that recognizing $B_1$-EPG graphs is NP-complete. Pergel and {\fontencoding{T1}\selectfont Rz\k{a}\.{z}ewski}~\cite{pergel2017edge} proved the same for $B_2$-EPG graphs and asked whether recognition remains NP-complete for every fixed $k\geq3$. Champseix et al.~\cite{champseix2021cpg} subsequently listed this question as an open problem. We settle this question by proving NP-completeness for every fixed $k\geq3$ (Theorems~\ref{thm3.1} and~\ref{thm4.1}), completing the complexity classification of $B_k$-EPG recognition.

	\par Our second main result concerns the interval number of a graph. In 1984, West and Shmoys~\cite{west1984recognizing} proved that deciding whether the interval number of a graph is at most $d$ is NP-complete for every fixed $d\geq2$. They left open the complexity of recognition at depth two and of computing the interval number of triangle-free graphs. Gy\'arf\'as and West~\cite{gyarfas1995multitrack} and later Braga de Queiroz et al.~\cite{braga2016interval} highlighted the special case of recognizing triangle-free $2$-interval graphs. In 2025, Ard\'evol Mart\'inez et al.~\cite{ardevolmartinez2025recognizing} noted that the complexity of recognizing $d$-interval graphs of depth at most two was still open.

	\par We resolve these two questions, posed more than four decades ago, by proving that recognizing $d$-interval graphs is NP-complete even for bipartite graphs, for every fixed $d\geq2$ (Theorem~\ref{thm4.2}). Since every bipartite graph is triangle-free and every $d$-interval representation of a triangle-free graph has depth at most two, the same reduction establishes both results.
	
	\par Our proofs use two different approaches. For $k=3$, we reduce from the problem of partitioning the vertex set of a graph into two sets that each induce a caterpillar forest, whose NP-hardness follows from a theorem of Farrugia~\cite{farrugia2004vertex}. For $k\geq4$, we exploit the relationship between interval number and bend number. We first use gaps between disjoint intervals to encode a Hamiltonian path. We then force all edges of one copy of the input graph to be represented on a common grid segment, establishing a linear-time reduction from $d$-interval recognition on triangle-free graphs without isolated vertices to $B_k$-EPG recognition, where $d=1+\lfloor k/4\rfloor$.
	
	\par Finally, we consider the maximum clique problem. Bousquet and Heinrich~\cite{bousquet2017computing} gave a polynomial-time algorithm for finding a maximum clique when a $B_2$-EPG representation is given. Pergel and {\fontencoding{T1}\selectfont Rz\k{a}\.{z}ewski}~\cite{pergel2017edge} stated that \textsc{Clique} is NP-complete on $B_3$-EPG graphs. We give an explicit three-bend EPG representation for a family of graphs studied by Francis et al.~\cite{francis2015maximum} (Lemma~\ref{lem5.2}). This yields a direct proof that \textsc{Clique} is NP-complete (Theorem~\ref{thm5.1}) and that finding a maximum clique is APX-hard (Corollary~\ref{cor5.1}), even when the paths are given and each has exactly three bends.
	
	\par Section~2 introduces the notation and proves that $B_k$-EPG recognition belongs to NP. Sections~3 and~4 deal with recognition, and Section~5 considers maximum clique.
	
	\section{Preliminaries}
	\par All graphs are finite, simple, and undirected. For a graph $G$, write $\overline{G}$ for its complement, $\alpha(G)$ for its independence number, and $\omega(G)$ for its clique number. For $T\subseteq V(G)$, let $G[T]$ be the subgraph induced by $T$.
	
	\par The square grid has vertex set $\mathbb Z^2$. Two points are joined by an edge if they are one unit apart on the same row or column. For each vertex $v$, let $P_v$ denote the grid path representing $v$. A {\em segment} is a maximal straight part of a path. The {\em supporting line} of a segment is the unique
	horizontal or vertical line containing it. Two paths share a grid edge exactly when they have collinear segments that overlap in positive length. A perpendicular crossing or a shared endpoint alone gives no edge. We sometimes draw paths with rational coordinates and then scale the drawing to the integer grid.
	
	\par In a {\em $d$-interval representation}, each vertex receives a nonempty union of at most $d$ bounded closed intervals on the real line. Two distinct vertices are adjacent exactly when their sets intersect. We may merge intervals of the same vertex that overlap or touch, so its remaining intervals are pairwise disjoint. The {\em interval number} of a graph is the least $d$ for which it has such a representation. A representation has {\em depth at most two} if no point belongs to the sets of more than two vertices. Every representation of a triangle-free graph has this property, since three sets containing the same point give a triangle.
	
	\begin{lemma}\label{lem2.1}
		For each fixed $k\geq0$, $B_k$-EPG recognition belongs to NP. Every nonempty $n$-vertex graph with a $B_k$-EPG representation has one on $\{1,\ldots,(k+2)n\}^2$.
	\end{lemma}
	\begin{proof}
		\par The paths have at most $(k+2)n$ endpoints and bends in total. On each axis, replace every distinct coordinate by its rank. This preserves the order and equality of coordinates, so it preserves positive-length overlaps, simplicity, and all bends. List the new coordinates in order along each path. For fixed $k$, the list uses $O(n\log(n+1))$ bits. A verifier checks the paths, their bend counts, and all adjacencies by comparing segments. For the empty graph, the list is empty.
	\end{proof}

	\section{EPG recognition for three bends}
	\par We reduce from a partition problem. Each vertex of the input graph has a marker in each of 105 copies of a construction. We recover a partition from the marker paths in one copy. For the converse, we use the partition to draw all the paths.

	\par A {\em caterpillar} is a tree with a path, called a {\em spine}, such that every vertex lies on the spine or has a neighbor on it. Let $\mathcal{C}$ be the class of caterpillar forests, including the empty graph. Disjoint unions preserve $\mathcal{C}$. Deleting an edge outside a spine separates a leaf. Deleting a spine edge leaves a spine in each of the two components. We can delete a vertex by deleting its incident edges and then removing the isolated vertex. Thus $\mathcal{C}$ is closed under taking subgraphs and is an additive induced-hereditary property.
	
	\par The class $\mathcal{C}$ contains $K_2$ and excludes $K_3$. The exception in Farrugia's theorem~\cite{farrugia2004vertex} occurs when the graphs admitting the partition are exactly the bipartite graphs. Here $K_3$ admits a partition into $K_2$ and $K_1$, both in $\mathcal{C}$. Thus the theorem applies with both properties equal to $\mathcal{C}$. It follows that deciding whether $V(G)$ can be partitioned into two sets that each induce a caterpillar forest is NP-hard. Either set may be empty.
	
	\begin{lemma}\label{lem3.1}
		Let $\mathcal P$ be a family of $s$ grid paths with at most three bends each. There is a set $Z$ of at most $f(s)=5s+4s^2$ grid points with the following property. Suppose a grid path $P$ has at most three bends and avoids $Z$. At most two segments of $P$ share a grid edge with a path in $\mathcal P$. If a segment $J$ of $P$ shares a grid edge with a segment $I$ of a path in $\mathcal P$, then $J\subseteq I$.
	\end{lemma}
	
	\begin{proof}
		\par Include in $Z$ all endpoints and bends of the paths in $\mathcal P$. Also include every intersection of a horizontal and a vertical line supporting segments of paths in $\mathcal P$. The endpoints and bends give at most $5s$ points. The supporting lines give at most $(2s)^2$ intersections. If $J$ overlapped $I$ in positive length and extended beyond $I$, then $J$ would contain an endpoint of $I$. If two consecutive segments of $P$ shared grid edges with paths in $\mathcal P$, their common bend would lie on two of the chosen supporting lines. Either case would force $P$ to meet $Z$. Among at most four segments in order, at most two can be chosen with no two consecutive.
	\end{proof}
	
	\par At most $4f(s)$ pairwise edge-disjoint paths of positive length meet $Z$. Each such path uses one of the four grid edges at a point of $Z$.
	
	\par Given three distinct vertices $a,b,c$, add a vertex $z$ and 337 pairwise nonadjacent vertices called {\em witnesses}. Join each witness to all four vertices $a,b,c,z$. Add no other edge incident with a new vertex. We call this the {\em common-edge gadget} on $a,b,c$.
	
	\begin{lemma}\label{lem3.2}
		Add the common-edge gadget on $a,b,c$. In every $B_3$-EPG representation of the resulting graph, the paths $P_a,P_b,P_c$ share a grid edge.
	\end{lemma}
	
	\begin{proof}
		Apply Lemma~\ref{lem3.1} to $P_a,P_b,P_c,P_z$. Since $4f(4)=336$, one of the witness paths avoids $Z$. This witness path shares grid edges with all four paths, using at most two of its segments. Choose a witness segment that shares a grid edge with $P_z$. It lies in $P_z$, so it cannot share a grid edge with any of $P_a,P_b,P_c$, as $z$ has no neighbor among $a,b,c$. At most one more witness segment can share grid edges with the four paths. It must meet all three of $P_a,P_b,P_c$ in grid edges, so Lemma~\ref{lem3.1} puts the whole segment in all three.
	\end{proof}

	\begin{figure}
		\centering
		\begin{tikzpicture}[x=1cm,y=1cm,font=\small]
			\draw[black,densely dashed,line width=.65pt] (0,0)--(5.9,0);
			\draw[black,densely dashed,line width=.65pt] (0,.83)--(5.9,.83);
			\node[right] at (5.95,0) {$P_a,P_b,P_c$};
			\node[right] at (5.95,.83) {$P_z$};
			\foreach \t in {.5,1.2,1.9,3.9,4.6,5.3}{
				\draw[black,line width=.75pt]
				(\t-.18,0)--(\t,0)--(\t,.83)--(\t+.18,.83);
			}
			\node at (2.9,.42) {$\cdots$};
		\end{tikzpicture}
		\caption{The common-edge gadget. The dashed lines show a common subsegment of $P_a,P_b,P_c$ and the parallel path $P_z$. Each bent path represents a witness.}
		\label{fig1}
	\end{figure}
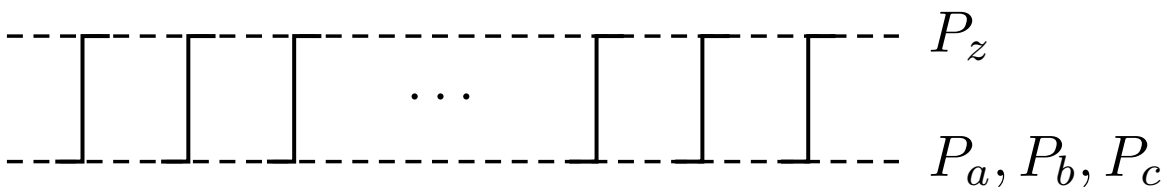

	\par To draw the gadget, choose a straight subsegment of positive length contained in all three paths. Assume that a small rectangle around it meets the existing paths only in collinear portions of the three paths. Inside the rectangle, draw $P_z$ as a parallel copy of part of the common subsegment. Choose 337 disjoint narrow strips perpendicular to the common subsegment. In each strip draw a two-bend witness path with one end segment on the common subsegment and the other on $P_z$ (Fig.~\ref{fig1}). Rational coordinates suffice. After drawing all the gadgets, we can scale to the integer grid.

	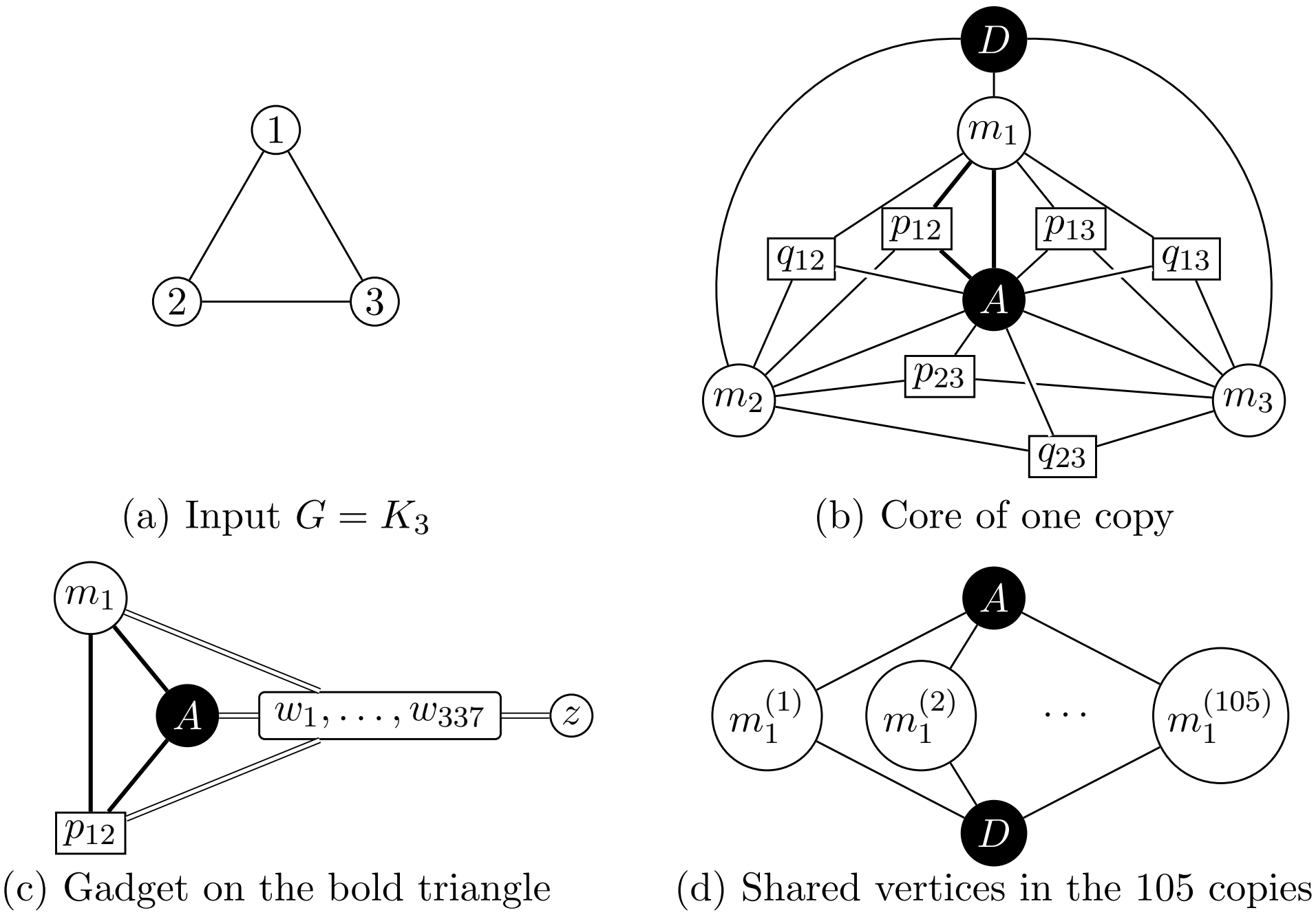
\begin{figure}
		\centering
		\begin{tikzpicture}[
			x=1cm,y=1cm,font=\small,line width=.55pt,
			marker/.style={circle,draw,fill=white,inner sep=1.5pt},
			connector/.style={rectangle,draw,fill=white,inner sep=2.2pt},
			hub/.style={circle,draw,fill=black,text=white,inner sep=2pt},
			witness set/.style={rectangle,rounded corners=1.5pt,draw,fill=white,
				inner xsep=4pt,inner ysep=3pt},
			bundle/.style={double=white,double distance=1pt,line width=.35pt},
			bridge/.style={preaction={draw=white,line width=2.7pt}},
			example/.style={line width=1.15pt}
			]
			\begin{scope}[shift={(-3.65,0)}]
				\node[marker] (v1) at (0,1.55) {$1$};
				\node[marker] (v2) at (-.95,-.1) {$2$};
				\node[marker] (v3) at (.95,-.1) {$3$};
				\draw (v1)--(v2)--(v3)--(v1);
				\node at (0,-2.18) {(a) Input $G=K_3$};
			\end{scope}
			\begin{scope}[shift={(3.25,0)}]
				\node[hub] (A) at (0,-.08) {$A$};
				\node[hub] (D) at (0,2.42) {$D$};
				\node[marker] (m1) at (0,1.52) {$m_1$};
				\node[marker] (m2) at (-2.45,-1.05) {$m_2$};
				\node[marker] (m3) at (2.45,-1.05) {$m_3$};
				\foreach \ij/\px/\py/\qx/\qy in {
					12/-.74/.60/-1.85/.31,
					13/.74/.60/1.85/.31,
					23/-.52/-.82/.66/-1.59
				}{
					\node[connector] (p\ij) at (\px,\py) {$p_{\ij}$};
					\node[connector] (q\ij) at (\qx,\qy) {$q_{\ij}$};
				}
				\foreach \i/\j in {1/2,1/3,2/3}{
					\draw (m\i)--(p\i\j)--(m\j);
					\draw (m\i)--(q\i\j)--(m\j);
				}
				\draw (D)--(m1);
				\draw (D) .. controls (-1.95,2.46) and (-3.03,.82) .. (m2);
				\draw (D) .. controls (1.95,2.46) and (3.03,.82) .. (m3);
				\foreach \v in {m2,m3,p13,p23} \draw (A)--(\v);
				\foreach \v in {q12,q13,q23} \draw[bridge] (A)--(\v);
				\draw[example] (A)--(m1)--(p12)--(A);
				\node at (0,-2.18) {(b) Core of one copy};
			\end{scope}
			\begin{scope}[shift={(-3.65,-4.08)}]
				\node[marker] (endmark) at (-1.78,1.13) {$m_1$};
				\node[connector] (endcon) at (-1.78,-1.13) {$p_{12}$};
				\node[hub] (endA) at (-.85,0) {$A$};
				\node[witness set] (W) at (1,0) {$w_1,\ldots,w_{337}$};
				\node[marker] (z) at (2.84,0) {$z$};
				\draw[example] (endA)--(endmark)--(endcon)--(endA);
				\foreach \v in {endA,endmark,endcon,z} \draw[bundle] (\v)--(W);
				\node at (0,-1.68) {(c) Gadget on the bold triangle};
			\end{scope}
			\begin{scope}[shift={(3.25,-4.08)}]
				\node[hub] (allA) at (0,1.13) {$A$};
				\node[hub] (allD) at (0,-1.13) {$D$};
				\node[marker] (first) at (-2.18,0) {$m_1^{(1)}$};
				\node[marker] (second) at (-.70,0) {$m_1^{(2)}$};
				\node at (.72,0) {$\cdots$};
				\node[marker] (last) at (2.18,0) {$m_1^{(105)}$};
				\foreach \v in {first,second,last} \draw (allA)--(\v)--(allD);
				\node at (0,-1.68) {(d) Shared vertices in the 105 copies};
			\end{scope}
		\end{tikzpicture}
		\caption{Construction of $H(K_3)$. For each input edge $uv$, attach a separate gadget to each triangle $(A,m_w,r)$ in (b) with $w\in\{u,v\}$ and $r\in\{p_{uv},q_{uv}\}$. This gives four gadgets per edge and 12 per copy. (c) shows the gadget on the bold triangle. Each double line represents edges from its endpoint to all 337 witnesses in the box. The witnesses are pairwise nonadjacent. (d) shows how the copies share $A$ and $D$, using the marker for vertex~1 as an example. All other vertices belong to just one copy, and no edges join private vertices from different copies.}
		\label{fig2}
	\end{figure}
	
	\par Start $H(G)$ with two nonadjacent vertices $A,D$ (Fig.~\ref{fig2}). As in the proof of Theorem~2 by Pergel and {\fontencoding{T1}\selectfont Rz\k{a}\.{z}ewski}~\cite{pergel2017edge}, we use copies that share only $A,D$. Make 105 copies of the following construction, with no edges between their private vertices.
	\begin{enumerate}[label=\textnormal{(\roman*)}]
		\item For each $v\in V(G)$, add a {\em marker} $m_v$ adjacent to $A$ and $D$. The markers form an independent set.
		\item For each $uv\in E(G)$, add two {\em connectors} $p_{uv},q_{uv}$, each adjacent to $A,m_u,m_v$. All connectors form an independent set.
		\item For each $uv\in E(G)$, each $r\in\{p_{uv},q_{uv}\}$ and each $w\in\{u,v\}$, add a separate common-edge gadget on $A,m_w,r$.
	\end{enumerate}
	\par Add no other edges. Each copy uses one marker per vertex of the input graph and two connectors and four constant-size gadgets per edge. Thus $H(G)$ has exactly $2+105(|V(G)|+1354|E(G)|)$ vertices and $O(|V(G)|+|E(G)|)$ edges and can be constructed in linear time.

	\begin{lemma}\label{lem3.3}
		If $H(G)$ has a $B_3$-EPG representation, then $V(G)$ can be partitioned into two sets that each induce a caterpillar forest.
	\end{lemma}
	
	\begin{proof}
		\par Apply Lemma~\ref{lem3.1} to $P_A,P_D$ in a representation of $H(G)$. All markers, including those in different copies, are pairwise nonadjacent. At most $4f(2)=104$ marker paths meet $Z$. In at least one of the 105 copies every marker path avoids $Z$. Fix such a copy.
		
		\par Each marker path $P_{m_v}$ shares grid edges with both $P_A$ and $P_D$. By Lemma~\ref{lem3.1}, a segment sharing a grid edge with both would lie in both. This would make $A$ and $D$ adjacent. The same lemma allows at most two segments of $P_{m_v}$ to share grid edges with these paths. Hence exactly one segment, denoted by $I_v$, shares a grid edge with $P_A$, and it lies in a segment of $P_A$. Let $X$ consist of the vertices for which $I_v$ is horizontal, and let $Y=V(G)\setminus X$. We prove that $G[X]$ is a caterpillar forest. Exchanging rows and columns gives the same result for $G[Y]$.
		
		\par Let $uv\in E(G[X])$. For either connector $r\in\{p_{uv},q_{uv}\}$ and either endpoint $w\in\{u,v\}$, Lemma~\ref{lem3.2} gives a grid edge common to $P_A,P_{m_w},P_r$. This edge lies on $I_w$, the only segment of $P_{m_w}$ that shares a grid edge with $P_A$. Thus each connector overlaps both $I_u$ and $I_v$. Suppose the intervals lie on the same row. They have disjoint interiors since the markers are independent. A path with at most three bends has at most one horizontal segment on a given row. If it has two horizontal segments, a vertical segment of positive length separates them. Each connector must therefore have a segment that overlaps both intervals in positive length. If there is a gap between the intervals, both connector segments cover the gap. If the intervals share an endpoint, both segments contain a neighborhood of that point on the row. Either case gives a grid edge common to the two connectors, which are nonadjacent. Thus the intervals lie on different rows.
		
		\par The horizontal segments of $P_A$ lie on at most two rows. For each $v\in X$, enlarge $I_v$ using the connectors for edges of $G[X]$ incident with $v$. Include the entire horizontal segment of each such connector on the row of $I_v$. Each added segment overlaps $I_v$ in positive length, so the union $J_v$ is a closed interval.
		
		\par On each row, distinct intervals $J_v$ have disjoint interiors. Indeed, distinct markers share no grid edge, and distinct connectors share no grid edge. A connector used in $J_v$ has just two marker neighbors. Its other marker neighbor has its interval on the opposite row. Thus on the row of $I_v$ the connector can overlap no other marker interval in positive length and contributes to no other $J_w$. Segments assigned to different intervals on this row can therefore meet only at points. A finite union of such intersections cannot contain an interval of positive length.
		
		\par For an edge $uv$ of $G[X]$, each connector has a vertical segment joining the rows of $I_u,I_v$ at the ends of its horizontal segments. Write $x_p,x_q$ for the columns of the two vertical segments. These columns are distinct, since otherwise the connectors would share the vertical grid edges between the two rows. The projections of $J_u,J_v$ onto the horizontal axis both contain $x_p$ and $x_q$. Both projections contain the interval between these two distinct columns, so their interiors intersect.
		
		\par Let $F$ be the intersection graph of the interiors of the projections of $J_v$ for $v\in X$. Intervals from the same row have disjoint interiors, so grouping the intervals by their row gives a bipartition of $F$. Every edge of $G[X]$ joins two intersecting interval interiors, so $G[X]$ is a spanning subgraph of $F$.
		
		\par On a cycle of length at least four, choose an interval with the smallest right endpoint. For closed intervals, both cycle neighbors contain that endpoint. For the open intervals of $F$, both contain all points sufficiently close to it on the left. In either case the neighbors intersect, giving a chord. A shortest cycle in $F$ would be induced and, by bipartiteness, would have length at least four. Thus $F$ is a forest. Suppose a vertex of $F$ had three neighbors of degree at least two. Their intervals are pairwise disjoint. The interval of the vertex meets the leftmost and rightmost of the three, so it contains the middle one. Any other neighbor of the middle vertex then gives a triangle, a contradiction. Hence in every tree of $F$ the vertices of degree at least two induce a graph of maximum degree at most two. These vertices form a connected set whenever any exist, since the path between any two of them contains no leaf. They therefore form a spine. Trees with at most two vertices are also caterpillars. Since $\mathcal{C}$ is closed under edge deletion, $G[X]\in\mathcal{C}$.
	\end{proof}
	
	\begin{lemma}\label{lem3.4}
		If $V(G)=X\mathbin{\dot\cup}Y$ and both $G[X]$ and $G[Y]$ are caterpillar forests, then $H(G)$ has a $B_3$-EPG representation.
	\end{lemma}
	
	\begin{proof}
		\par Represent each caterpillar forest by intervals as follows. In each component, number the vertices along a spine and give its $i$th vertex the interval $[3i,3i+4]$. For the neighbors of this vertex off the spine, choose pairwise disjoint closed intervals of positive length with rational endpoints in $(3i+1,3i+3)$. This open interval misses both neighboring spine intervals when they exist. Translate the intervals for different components into disjoint ranges. For an isolated vertex use one interval. Adjacent vertices have intervals that overlap in positive length, and a positive gap separates the intervals of nonadjacent vertices. In particular, the intervals on each side of a bipartition of either forest are pairwise disjoint.
		
		\par Draw the paths for $A,D$ through the following points in order.
		\[
		\begin{aligned}
			P_A&:\ (1,0),(10,0),(10,10),(0,10),(0,1),\\
			P_D&:\ (1,-1),(11,-1),(11,11),(-1,11),(-1,1).
		\end{aligned}
		\]
		\par Each path has three bends and follows the boundary of a square, with a gap at the lower left corner. The square for $P_A$ lies inside the square for $P_D$. Fix a bipartition of each forest. Place the two parts of $G[X]$ on the top and bottom sides of the inner square, using the intervals as horizontal coordinates. Place the two parts of $G[Y]$ on the left and right sides, using their intervals as vertical coordinates. Give each copy its own rational subinterval of $(2,8)$, disjoint from those for the other copies. Within each copy, use the same increasing affine map with rational coefficients on both parts of each forest to fit its intervals into the chosen subinterval. Write $I_v$ for the resulting interval on the boundary.
		
		\par Draw $P_{m_v}$ along $I_v$. At one endpoint, turn outward and continue to the corresponding side of $P_D$. Turn again and follow $P_D$ up to the point opposite the midpoint of $I_v$. The last segment projects onto half of $I_v$. Since the intervals on each side are pairwise disjoint and away from the corners, the same holds for these last segments. Each marker path has two bends and shares a segment of positive length with each of $P_A$ and $P_D$. Distinct marker paths share no segment of positive length.
		
		\par Consider an edge $uv$. When $u$ and $v$ belong to the same forest, their intervals lie on opposite sides of the square. When they belong to different forests, their intervals lie on adjacent sides. If $I_u,I_v$ lie on opposite sides, their projections onto an axis parallel to the sides overlap in positive length. Choose a coordinate in the interior of the overlap for each connector. At that coordinate, draw a segment perpendicular to the two sides and joining them. At each end add a short segment inside the corresponding marker interval.
		
		\par If the markers lie on adjacent sides, let $h$ denote the row containing the horizontal marker interval and $c$ the column containing the vertical marker interval. Choose $x_0$ in the interior of the horizontal marker's projection and $y_0$ in the interior of the vertical marker's projection. Draw the connector with bends at $(x_0,h),(x_0,y_0),(c,y_0)$ and a short end segment inside each marker interval. Fig.~\ref{fig4} shows both connectors in each case.
		
		\begin{figure}
			\centering
			\begin{tikzpicture}[x=.77cm,y=.77cm,font=\small]
				\begin{scope}
					\draw[black,densely dotted,line width=.45pt] (0,0)--(5.1,0) (0,2)--(5.1,2);
					\draw[black,double=white,double distance=1.35pt,line width=.45pt] (.5,2)--(3.8,2) (1.2,0)--(4.7,0);
					\draw (.98,2)--(1.5,2)--(1.5,0)--(1.9,0);
					\draw (2.65,2)--(3.1,2)--(3.1,0)--(3.55,0);
					\node[above] at (.7,2) {$I_u$};
					\node[below] at (4.35,0) {$I_v$};
				\end{scope}
				\begin{scope}[shift={(6.3,0)}]
					\draw[black,densely dotted,line width=.45pt] (0,2)--(4.8,2)--(4.8,-.15);
					\draw[black,double=white,double distance=1.35pt,line width=.45pt] (.3,2)--(2.5,2) (4.8,.04)--(4.8,1.6);
					\draw (1.05,2)--(1.5,2)--(1.5,.9)--(4.8,.9)--(4.8,.5);
					\draw (1.97,2)--(2.30,2)--(2.30,1.40)--(4.8,1.40)--(4.8,1.13);
					\node[above] at (.6,2) {$I_u$};
					\node[right] at (4.8,1.32) {$I_v$};
				\end{scope}
			\end{tikzpicture}
			\caption{The two connectors for markers on opposite sides (left) and on adjacent sides (right). Double lines mark the intervals $I_u$ and $I_v$. The segments between the sides use different columns in both drawings and different rows in the drawing on the right.}
			\label{fig4}
		\end{figure}
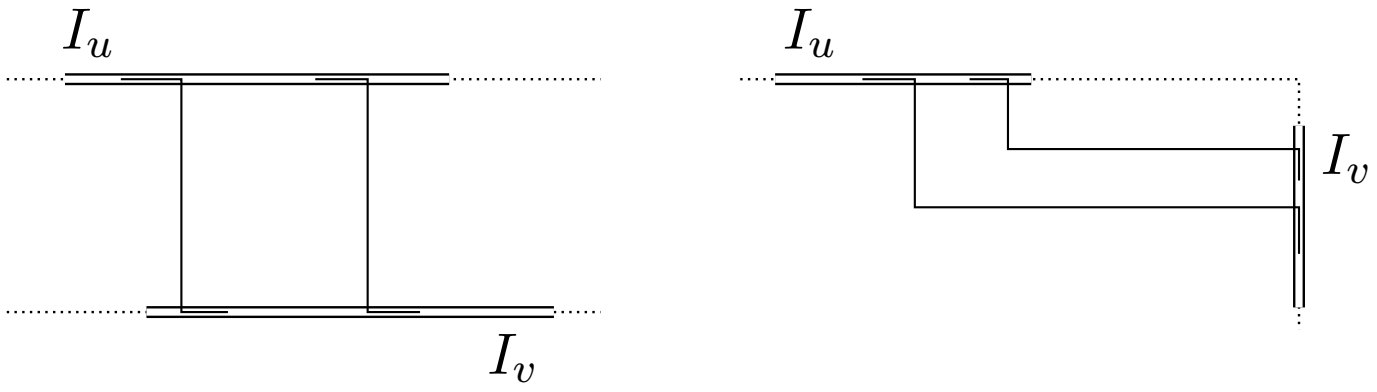
		
		\par First choose all coordinates for the lines inside the square. For each new line, choose a rational coordinate in the required open interval, avoiding marker endpoints and coordinates already used for a line in that direction. There are only finitely many values to avoid. The points where the connectors reach any side are now distinct and lie in the interiors of their marker intervals. Choose the end segments short enough to stay in those intervals and to be pairwise disjoint on each side. Distinct connectors can cross inside the square, but no two share a segment of positive length. A connector between opposite sides is a simple two-bend path. A connector between adjacent sides is a simple three-bend path, with both end segments away from the corner. The markers lie outside the inner square except along their boundary intervals. Thus the only paths drawn so far that overlap a connector in positive length are $P_A$ and its two marker paths.
		
		\par For each triple $A,m_w,r$ that requires a gadget, the three paths contain the terminal segment of $P_r$ on $I_w$. No other marker or connector overlaps this segment in positive length. Its interior contains a closed subsegment of positive length that avoids the finitely many endpoints, bends and perpendicular crossings. Choose a small rational rectangle about the subsegment that meets the drawing only in collinear portions of the three paths. The terminal segments for different triples are disjoint, so the rectangles can also be chosen pairwise disjoint. In each rectangle draw the local representation in Fig.~\ref{fig1}. This gives exactly the required gadget adjacencies. Multiply all coordinates by a common denominator. Each collinear overlap of positive length now contains a grid edge, and scaling preserves simplicity and the number of bends.
	\end{proof}
	
	\begin{theorem}\label{thm3.1}
		Recognizing $B_3$-EPG graphs is NP-complete.
	\end{theorem}
	
	\begin{proof}
		\par By Lemmas~\ref{lem3.3} and~\ref{lem3.4}, $H(G)$ has a $B_3$-EPG representation exactly when $G$ has the required partition. The construction takes polynomial time, and the partition problem is NP-hard. Lemma~\ref{lem2.1} gives membership in NP.
	\end{proof}
	
	\section{Interval number and EPG recognition}
	
	\par In this section, we establish two closely related complexity results. We first prove that recognizing $d$-interval graphs is NP-complete even for bipartite graphs, resolving two questions posed by West and Shmoys~\cite{west1984recognizing}. We then use this result to establish the NP-completeness of recognizing $B_k$-EPG graphs for every fixed $k\geq4$.
	
	\subsection{Recognizing bipartite $d$-interval graphs}
	
	\par We first reduce the Hamiltonian cycle problem for bipartite cubic graphs to a Hamiltonian path problem with prescribed ends. We then use the gaps between disjoint intervals to encode such a path.
	
	\begin{theorem}\label{thm4.1}
		For every fixed $k\geq4$, recognizing $B_k$-EPG graphs is NP-complete. A polynomial-time reduction from the Hamiltonian cycle problem for bipartite cubic graphs produces a graph with $O(n)$ vertices and edges, where $n$ is the number of vertices in the cubic graph.
	\end{theorem}
	
	\par We first turn the cycle problem into a path problem with prescribed ends. We will then use the order of disjoint intervals to record a path between these ends.
	
	\begin{lemma}\label{lem4.1}
		Deciding whether a bipartite graph $H$ with specified parts $B,Y$ has a Hamiltonian path is NP-complete even if $|B|=|Y|+1$, all vertices of $Y$ have degree two or three, and the only leaves of $H$ are two vertices of $B$.
	\end{lemma}
	
	\begin{proof}
		A Hamiltonian path certifies membership in NP. We reduce from the Hamiltonian cycle problem for bipartite cubic graphs, which is NP-complete even for $2$-connected planar inputs~\cite{akiyama1980np}. In a nonempty bipartite cubic graph $G$, choose a vertex $v$ and call its part $B$. Replace $v$ by $K_{3,2}$ with parts $\{p_0,p_1,p_2\}$ and $\{s,t\}$. Join the three former neighbors of $v$ to three different vertices among $p_0,p_1,p_2$. In the resulting graph $G'$, mark the edge $p_0s$. The vertices $p_i$ belong to $B$. Both parts gain two vertices, and $G'$ is cubic and bipartite with equal parts.
		
		\par For any two of $p_0,p_1,p_2$, there is a path between them that visits all five vertices of $K_{3,2}$ and uses $p_0s$. For the pair $p_0$ and $p_i$, let $p_j$ be the third vertex and take $p_0,s,p_j,t,p_i$. For $p_1,p_2$, take $p_1,s,p_0,t,p_2$. Thus any Hamiltonian cycle of $G$ extends to one of $G'$ through $p_0s$. Conversely, a Hamiltonian cycle of $G'$ uses a positive even number of the three edges leaving $K_{3,2}$, hence exactly two. Inside the copy it follows a spanning path. Contracting the path to $v$ gives a Hamiltonian cycle of $G$.
		
		\par Delete $p_0s$ from $G'$. Add three new vertices $y_*,b_*,b^*$ and the edges $p_0y_*,y_*b_*,sb^*$. Assign $y_*$ to $Y$ and $b_*,b^*$ to $B$. The resulting graph $H$ has exactly two leaves, $b_*,b^*$, and $|B|=|Y|+1$. The vertex $y_*$ has degree two. Every vertex of $G'$ still has degree three in $H$, since $p_0$ and $s$ each lose one edge and gain one. From a Hamiltonian cycle of $G'$ through $p_0s$, we obtain a Hamiltonian path of $H$ by deleting the marked edge and extending both ends along the new paths. Conversely, a Hamiltonian path of $H$ has the two leaves as its ends. Removing the new paths and restoring $p_0s$ gives a Hamiltonian cycle of $G'$ through that edge. The construction takes polynomial time.
	\end{proof}
	
	\par Represent a bipartite graph $H$ from Lemma~\ref{lem4.1} on the real line as follows. Give each $b\in B$ one nonempty closed interval $I_b$ and each $y\in Y$ at most $d_H(y)-1$ nonempty closed intervals. Two vertices are adjacent in $H$ exactly when their sets intersect.
	
	\begin{lemma}\label{lem4.2}
		Such a representation exists if and only if $H$ has a Hamiltonian path. Each Hamiltonian path in $H$ yields a representation with rational endpoints in which the sets assigned to adjacent vertices share an interval of positive length.
	\end{lemma}
	
\begin{figure}
		\centering
		\begin{tikzpicture}[x=1.22cm,y=.6cm,font=\small]
			\foreach \s/\t/\v in {0/1.4/1,2/3.4/2,4/5.4/3,6/7.4/4}{
				\draw[black,line width=1.6pt] (\s,0)--(\t,0);
				\node[above] at ({(\s+\t)/2},0) {$b_{\v}$};
			}
			\draw[black,line width=1.1pt] (1.2,-1)--(2.2,-1) (4.6,-1)--(4.9,-1);
			\draw[black,line width=1.1pt] (3.2,-2)--(4.2,-2);
			\draw[black,line width=1.1pt] (5.2,-3)--(6.2,-3);
			\foreach \y/\v in {-1/1,-2/2,-3/3}
			\node[left] at (-.1,\y) {$y_{\v}$};
		\end{tikzpicture}
		\caption{All rows use the same horizontal coordinate. Reading the gaps from left to right gives the path $b_1y_1b_2y_2b_3y_3b_4$. The short interval of $y_1$ inside $I_{b_3}$ gives the additional edge $y_1b_3$.}
		\label{fig5}
	\end{figure}
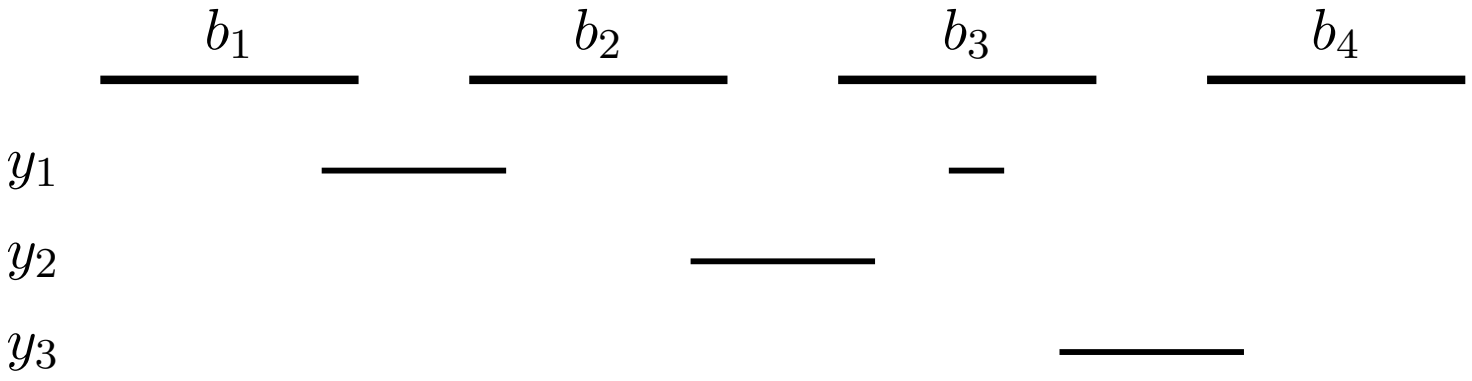

	\begin{proof}
		\par In any such representation, the intervals for $B$ are disjoint. List them from left to right as $I_{b_1},\ldots,I_{b_m}$, where $m=|B|$. For each $i<m$, choose a point $g_i$ in the open gap between $I_{b_i}$ and $I_{b_{i+1}}$.
		
		\par Each $y\in Y$ has at most $d_H(y)-1$ intervals. Together they meet the $d_H(y)$ distinct intervals of its neighbors. Some interval of $y$ therefore meets $I_{b_i}$ and $I_{b_j}$ with $i<j$. It contains the points $g_i$ through $g_{j-1}$ and meets the intervals on both sides of each intervening gap. Assign one of these gaps to $y$. If the gap between $I_{b_h}$ and $I_{b_{h+1}}$ were assigned to two distinct vertices of $Y$, both of their sets would contain $g_h$, contradicting the independence of $Y$. There are $m-1=|Y|$ gaps, so every gap receives a different vertex. If $y_i$ receives the gap between $I_{b_i}$ and $I_{b_{i+1}}$, then $b_i$ and $b_{i+1}$ are both adjacent to $y_i$. This gives the Hamiltonian path
		\[
		b_1,y_1,b_2,y_2,\ldots,b_{m-1},y_{m-1},b_m.
		\]
		
		\par Conversely, a Hamiltonian path of $H$ alternates between the parts and has both ends in $B$. Index the vertices in path order as above. Let $I_{b_i}=[4i,4i+2]$ and give $y_i$ the interval $[4i+3/2,\,4(i+1)+1/2]$. It overlaps both $I_{b_i}$ and $I_{b_{i+1}}$ in positive length. These intervals spanning the gaps are disjoint and leave $(4j+1/2,\,4j+3/2)$ free in each $I_{b_j}$. For every other neighbor $b_j$ of $y_i$, give $y_i$ a short interval in this free part. Within each $I_{b_j}$, choose the short intervals to be disjoint, of positive length, and with rational endpoints. Each $y_i$ uses one interval across a gap and $d_H(y_i)-2$ short intervals, hence $d_H(y_i)-1$ in total. The intersections give exactly the required edges (Fig.~\ref{fig5}).
	\end{proof}
	
	\par Fix an integer $d\geq2$. The {\em support} of a subgraph is the union of the intervals assigned to its vertices. We use the block argument of West and Shmoys~\cite{west1984recognizing}.
	
	\begin{lemma}\label{lem4.3}
		Let $T_d=K_{2d,2d}-st$, where $s$ and $t$ are the endvertices of the deleted edge. In every $d$-interval representation of $T_d$, the support is an interval. In some representation, only $s$ covers the left endpoint, only $t$ covers the right endpoint, and each vertex covers an open subinterval covered by no other vertex.
	\end{lemma}
	
	\begin{proof}
		\par Merge any intervals of the same vertex that meet, as in Section~2. Let $F$ be the intersection graph of the resulting intervals. A triangle in $F$ would have three distinct vertex labels and give a triangle in $T_d$. Interval graphs are chordal, so $F$ is a forest. It has at most $d|V(T_d)|=4d^2$ vertices and at least $|E(T_d)|=4d^2-1$ edges, since each edge of $T_d$ requires two intersecting intervals with the corresponding labels. A forest with $N$ vertices and $c$ components has $N-c$ edges. These bounds force $c=1$, so the union of the intervals is connected.
		
		\par The graph $T_d$ is connected and its only odd-degree vertices are $s$ and $t$. Take an Euler trail from $s$ to $t$ with vertex sequence $v_0,\ldots,v_m$. Each internal occurrence uses two incident edges. A vertex of degree $2d$ thus occurs $d$ times. Each of $s,t$ has degree $2d-1$ and occurs once at an end and $d-1$ times internally. Assign $[3i,3i+4]$ to $v_i$ for $0\le i\le m$. Two distinct assigned intervals meet exactly when their positions are consecutive, and $(3i+1,3i+3)$ is covered only by the interval at position $i$. The two ends of the support belong only to the first and last vertices, respectively.
	\end{proof}
	
	\par For a graph $H$ and a function $\lambda\colon V(H)\to\{1,\ldots,d\}$, a {\em representation with capacities $\lambda$} assigns at most $\lambda(v)$ intervals to each $v$. To convert these bounds into the same bound $d$ at every vertex, attach $d-\lambda(v)$ separate gadgets at $v$. In each gadget, take three disjoint copies $L,M,R$ of $T_d$ and add the edges $t_Ls_M$ and $t_Ms_R$. Choose $h\in V(M)\setminus\{s_M,t_M\}$ and add $vh$. Denote the resulting graph by $H_d(\lambda)$. There are no further edges.
	
	\begin{lemma}\label{lem4.4}
		The graph $H_d(\lambda)$ has a $d$-interval representation if and only if $H$ has a representation with capacities $\lambda$. If $H$ is bipartite, then $H_d(\lambda)$ is bipartite. For fixed $d$, the construction takes linear time.
	\end{lemma}
	
	\begin{proof}
		\par In a $d$-interval representation of $H_d(\lambda)$, let $I_L,I_M,I_R$ be the supports of the three copies in one gadget. They are intervals by Lemma~\ref{lem4.3}. The bridge $t_Ls_M$ makes $I_L$ and $I_M$ meet. At a common point the only possible labels from the two copies are $t_L$ and $s_M$. A point covered by any other vertex of $L$ must lie outside $I_M$, and a point covered by any other vertex of $M$ must lie outside $I_L$. The two intervals meet, and each has a point outside the other. Thus $I_L$ contains exactly one endpoint of $I_M$. The same argument applies to $I_R$. As there are no edges between $L$ and $R$, the intervals $I_L$ and $I_R$ are disjoint and cover opposite endpoints of $I_M$.
		
		\par Choose an interval $J$ of $v$ meeting the set of $h$. The vertex $v$ has no neighbor in $L$ or $R$, so $J$ misses both endpoints of $I_M$. Since $J$ meets $I_M$, it lies inside $I_M$. Every point of $J$ is therefore covered by some vertex of $M$. No other original vertex can meet $J$, since $v$ is the only original vertex with a neighbor in $M$. Middle copies in different gadgets have no edges between them and hence have disjoint supports. We can thus delete a different interval of $v$ for each gadget at $v$ and preserve every edge of $H$. This leaves at most $\lambda(v)$ intervals at $v$. If an isolated vertex loses all its intervals, give it an interval disjoint from the rest.
		
		\par Conversely, start with a representation of $H$ with capacities $\lambda$. In an unused part of the line for each gadget, draw the three copies in the order $L,M,R$ using the Euler trail. Overlap consecutive ends slightly to give the two bridge edges. Add an interval inside an open subinterval covered only by $h$ and assign it to $v$. This gives exactly the required edges with at most $d$ intervals per vertex. Each $T_d$ is bipartite, and all edges joining the copies to one another or to $H$ are bridges. For fixed $d$, each original vertex gains only a constant number of vertices and edges.
	\end{proof}
	
	\begin{theorem}\label{thm4.2}
		For every fixed integer $d\ge 2$, the following problems are NP-complete.
		\begin{enumerate}
			\item[(i)] Deciding whether a given bipartite graph without isolated vertices has interval number at most $d$.
			\item[(ii)] Deciding whether a given graph admits a $d$-interval representation of depth at most two.
		\end{enumerate}
	\end{theorem}
	
	\begin{proof}
		Given an instance $H$ of Lemma~\ref{lem4.1}, take $\lambda(x)=1$ for $x\in B$ and $\lambda(y)=d_H(y)-1$ for $y\in Y$. These capacities are at most $2\le d$. By Lemmas~\ref{lem4.2} and~\ref{lem4.4}, $H$ has a Hamiltonian path if and only if the bipartite graph $H_d(\lambda)$ has interval number at most $d$. Every $x\in B$ gains $d-1\ge1$ neighbors, every $y\in Y$ already has degree at least two, and each new vertex has a neighbor in its block. Thus $H_d(\lambda)$ has no isolated vertices. Every representation of a bipartite graph has depth at most two, as three vertices covering one point would form a triangle. Thus the same reduction proves hardness for depth-two recognition. For membership in NP, list the endpoint ranks for each vertex, giving equal endpoints the same rank. The verifier checks the interval counts and all adjacencies. For the depth bound, it also counts the vertices represented at each endpoint. This suffices since any family of closed intervals with a common point contains its largest left endpoint in common.
	\end{proof}
	
	\subsection{From interval representations to EPG representations}
	
	\par Heldt et al.~\cite{heldt2014bend} observed that every $d$-interval graph admits an EPG representation with at most $4(d-1)$ bends per path. Our reduction also requires us to recover a $d$-interval representation of the input graph from any $B_k$-EPG representation of the constructed graph. To do so, we force all edges of one copy of the input graph to be represented on a common grid segment.

	\par For the rest of this section fix $k\geq4$ and set
	\[
	r=\left\lceil\frac{k+1}{2}\right\rceil,\qquad d=\left\lfloor\frac{k}{4}\right\rfloor+1,\qquad F(t)=(k+2)t+(rt)^2 .
	\]
	
	\par When $k=4$, these bounds give $r=3$ grid segments in Lemma~\ref{lem4.5} and $d=2$ intervals per vertex.
	
	\begin{theorem}\label{thm4.3}
		Fix an integer $k\geq4$ and let $d=1+\lfloor k/4\rfloor$. There is an algorithm that takes a triangle-free graph $G$ without isolated vertices and constructs a graph $R_k(G)$ in time $O(1+|V(G)|+|E(G)|)$. The graph $R_k(G)$ is a $B_k$-EPG graph if and only if $G$ has a $d$-interval representation.
	\end{theorem}
	
	\par We extend the argument of Lemma~\ref{lem3.1} to paths with more bends.
	
	\begin{lemma}\label{lem4.5}
		For any $t$ fixed grid paths with at most $k$ bends each, there is a set $S$ of at most $F(t)$ grid points with the following property. In any path with at most $k$ bends that avoids $S$, at most $r$ segments share grid edges with the fixed paths. Each such segment lies in every fixed segment with which it shares a grid edge. Among pairwise edge-disjoint paths of positive length, at most $4|S|$ visit $S$.
	\end{lemma}
	\begin{proof}
		\par Take the endpoints and bends of the fixed paths, together with all intersections of a horizontal and a vertical line supporting their segments. There are at most $(k+2)t$ points of the first kind and at most $(rt)^2$ of the second. A segment overlapping a fixed segment cannot extend beyond it without meeting an endpoint. If two consecutive segments both overlap fixed segments, their bend is one of the selected line intersections. Of the at most $k+1$ segments in path order, at most $r$ can be chosen with no two consecutive. At most $4|S|$ pairwise edge-disjoint nontrivial paths can visit $S$, since a path visiting a grid point uses one of its four incident edges.
	\end{proof}
	
	\begin{lemma}\label{lem4.6}
		For every fixed $k\geq4$, there is a gadget of constant size that forces the paths of a specified four-vertex clique $C$ to share a grid edge in every $B_k$-EPG representation of the resulting graph. The gadget can be drawn around a straight interval of positive length covered by exactly those four paths if a neighborhood of that interval meets only their collinear portions.
	\end{lemma}
	\begin{proof}
		\par Add $r-1$ independent auxiliary vertices $a_1,\ldots,a_{r-1}$ with no neighbors in $C$. Let $N=4F(r+3)+1$. Add $N$ independent witnesses $w_1,\ldots,w_N$, each adjacent to all four clique vertices and all auxiliary vertices. Add no further edges at the new vertices. Apply Lemma~\ref{lem4.5} to the $r+3$ clique and auxiliary paths. Some witness path avoids $S$. A witness segment that shares a grid edge with an auxiliary path lies in that path. If it met another auxiliary path or a clique path in a grid edge, the two corresponding vertices would be adjacent. For each auxiliary path, choose a witness segment sharing a grid edge with it. These $r-1$ segments are distinct, and none shares a grid edge with a clique path. At most one further witness segment can share grid edges with the fixed paths. It must meet all four clique paths in grid edges, so the lemma puts the entire segment in all four.
		
		\par Take the common interval to be horizontal. After scaling the grid if needed, draw $r-1$ parallel auxiliary segments at successive heights in a small rectangle above the interval. Give each witness a narrow vertical strip within the width common to the segments and the interval, with disjoint closures for different strips. The witness follows the $r$ levels in alternating directions and joins successive levels by vertical segments. It has $2(r-1)\leq k$ bends, and paths in different strips are disjoint.
	\end{proof}

	\begin{figure}
		\centering
		\begin{tikzpicture}[
			x=1cm,y=1cm,font=\small,
			level/.style={densely dashed,line width=.55pt},
			route/.style={line width=.9pt},
			vertex path/.style={line width=1.65pt},
			guide/.style={densely dotted,line width=.4pt}
			]
			\foreach \y/\name in {0/A,1.3/{Z_2},2.6/{Z_3}}{
				\draw[level] (.75,\y) -- (6.5,\y);
				\node[left] at (.75,\y) {$P_{\name}$};
			}
			\draw[route] (1.12,0) -- (6.08,0) -- (6.08,1.3)
			-- (1.12,1.3) -- (1.12,2.6) -- (6.08,2.6);
			\node[above] at (3.65,1.3) {$P_Q$};
			\draw[vertex path] (1.80,0) -- (3.17,0) -- (3.17,-.82)
			-- (4.35,-.82) -- (4.35,0) -- (5.65,0);
			\node[below] at (3.76,-.82) {$P_u$};
			\foreach \lo/\hi/\name in {1.55/2.79/v,4.92/5.88/t}{
				\draw[guide] (\lo,0) -- (\lo,.40)  (\hi,0) -- (\hi,.40);
				\draw[thin] (\lo,.34) -- (\lo,.46) -- (\hi,.46) -- (\hi,.34);
				\path (\lo,.46) -- node[above] {$P_{\name}$} (\hi,.46);
			}
			\draw[densely dashed,thin] (2.04,-.19) rectangle (2.56,.19);
			\node at (3.25,-1.7) {(a) One copy for the path $v$--$u$--$t$};
			\begin{scope}[xshift=7.70cm]
				\draw[level] (1.13,0) -- (6.52,0);
				\draw[level] (1.13,1.3) -- (6.52,1.3);
				\draw[level] (1.13,2.6) -- (6.52,2.6);
				\node[left] at (1.13,1.3) {$P_{a_1}$};
				\node[left] at (1.13,2.6) {$P_{a_2}$};
				\node[below] at (3.83,-.08) {$P_A,P_Q,P_u,P_v$};
				\foreach \x/\name in {1.72/1,4.97/N}{
					\begin{scope}[xshift=\x cm]
						\draw[route] (0,0) -- (.90,0) -- (.90,1.3)
						-- (0,1.3) -- (0,2.6) -- (.90,2.6);
						\node[above] at (.45,2.6) {$P_{w_{\name}}$};
					\end{scope}
				}
				\node at (3.79,.65) {$\cdots$};
				\node at (3.62,-1.7) {(b) Enlargement for $uv$};
			\end{scope}
		\end{tikzpicture}
		\caption{The construction for $k=4$. In (a), brackets mark the intervals of $v$ and $t$ on $P_A$. Four bends join the two intervals of $u$ below $P_A$. In (b), the dashed box for $uv$ is enlarged. The bottom line belongs to $P_A,P_Q,P_u,P_v$. Each of the two witnesses shown shares a grid edge with all four paths there and with each auxiliary path on the two levels above. There are $N=1441$ independent witnesses in all.}
		\label{fig6}
	\end{figure}
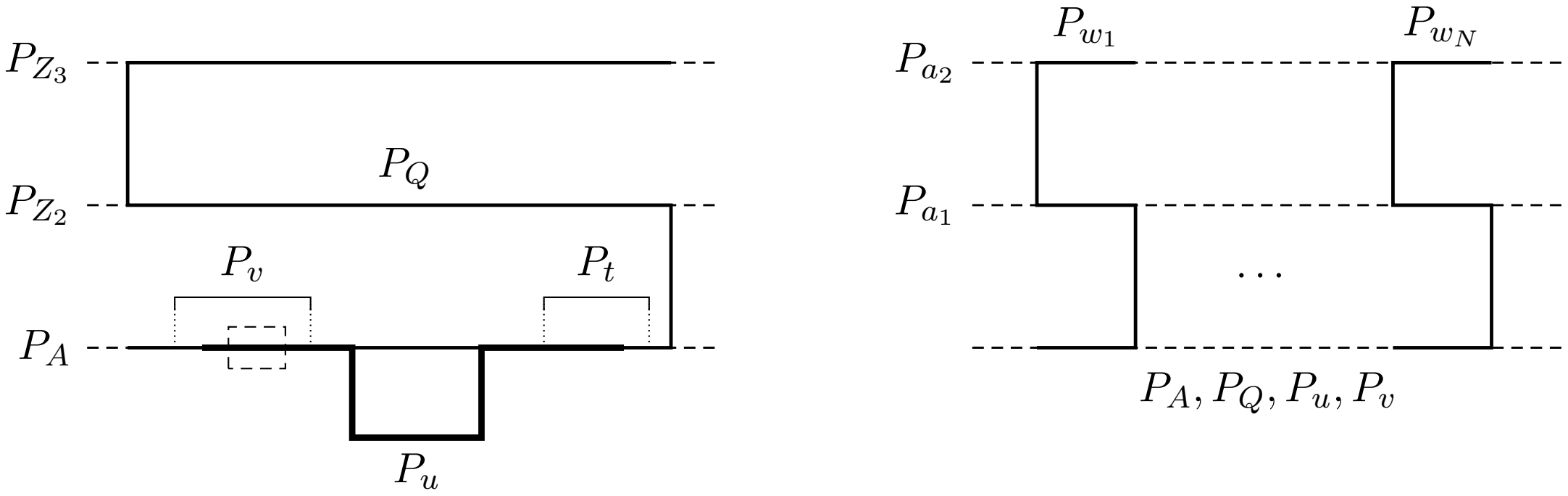

	\begin{proof}[Theorem~\ref{thm4.3}]
		\par If $V(G)$ is empty, take $R_k(G)$ to be a graph on one vertex. Otherwise start with $r$ independent vertices $Z_1,\ldots,Z_r$ and denote $Z_1$ by $A$. Make $4F(r)+1$ copies of the following construction, sharing only the $r$ vertices $Z_i$. For the $j$th copy, take an induced copy $G_j$ of $G$ and add a new vertex $Q_j$ adjacent to every $Z_i$. Join each vertex of $G_j$ to $A$ and $Q_j$. For each edge $uv$ of $G_j$, apply Lemma~\ref{lem4.6} to $\{A,Q_j,u,v\}$ with new auxiliary vertices and witnesses. Add no other edges. The number of copies and the number of vertices and edges added per input edge depend only on $k$.
		
		\par In a $B_k$-EPG representation of $R_k(G)$, apply Lemma~\ref{lem4.5} to the $r$ paths for the $Z_i$. The paths $P_{Q_j}$ are pairwise edge-disjoint, so some $P_{Q_j}$ avoids $S$. Fix such a copy and write $Q=Q_j$. For convenience, identify the vertices of $G_j$ with the corresponding vertices of $G$. Any segment of $P_Q$ that shares a grid edge with some $P_{Z_i}$ lies in that path. A segment sharing grid edges with two such paths would therefore give an edge between their vertices. Since $Q$ is adjacent to every $Z_i$, at least $r$ segments of $P_Q$ share grid edges with the fixed paths. Lemma~\ref{lem4.5} allows at most $r$ such segments, so there is exactly one for each $Z_i$. In particular, all grid edges common to $P_Q$ and $P_A$ lie on the same segment $J$ of $P_Q$. In the copy of this $Q$, each edge $uv$ of $G$ has, by Lemma~\ref{lem4.6}, a unit edge of $J$ shared by $P_u$ and $P_v$.
		
		\par Use the grid coordinate along $J$ to identify its line with $\mathbb R$. For each vertex $u$ in the chosen copy, number the segments of $P_u$ from $1$ in path order. Two segments on this line have indices of the same parity. Their indices cannot differ by two, since the intervening perpendicular segment would end on a different parallel line. If $q\geq1$ segments lie on the line, the last has index at least $1+4(q-1)$. The path has at most $k+1$ segments, so $q\leq 1+\lfloor k/4\rfloor=d$. Intersect these segments with $J$. For each intersection $[s,t]$ of positive length, assign the closed interval
		\[
		[s+\tfrac14,\,t-\tfrac14]
		\]
		to $u$. The endpoints of each original overlap $[s,t]$ are integers. If two such overlaps share a unit grid edge, both shortened intervals contain its midpoint. If the overlaps are disjoint or meet at only one endpoint, the shortened intervals are disjoint. For each edge of $G$, the midpoint of the forced grid edge lies in both shortened intervals. Conversely, an intersection gives a shared grid edge, hence an adjacency in the induced copy of $G$. Each vertex receives an interval since it has an incident edge.
		
		\par Conversely, take a $d$-interval representation of $G$ and merge intervals of the same vertex that meet. For each edge $uv$, choose a point in the sets of both endpoints. A third vertex at that point would form a triangle with $u,v$, so different edges give different points. Number them from left to right with ranks $1,\ldots,|E(G)|$. Discard each component interval that contains no chosen point. Every vertex keeps at least one interval, as it has a neighbor. Each remaining interval contains a consecutive set of ranks, and each rank occurs in exactly two intervals, one for each end of its edge. For a component containing ranks $i$ through $j$, take its new left endpoint in $(4i-1,4i-\tfrac12)$ and its new right endpoint in $(4j+\tfrac12,4j+1)$. Choose all endpoints rational and distinct. The new interval contains $[4h-\tfrac14,4h+\tfrac14]$ for each $i\leq h\leq j$. For two disjoint rank sets, if the first ends at $j$ and the second starts at $\ell>j$, then $4j+1<4\ell-1$. Their new intervals are therefore disjoint. Thus no new edge appears, and the two ends of each edge still share the interval reserved for its rank. No third vertex covers any point of that interval.
		
		\par Draw the global paths as horizontal segments of equal length. Place $P_{Z_i}$ at height $i-1$, so $P_A$ lies at height zero. Give the copies pairwise disjoint closed vertical strips within the common width of the segments. In the strip corresponding to $G_j$, draw $P_{Q_j}$ across the levels in alternating directions, starting on $P_A$ and joining successive levels along the strip boundaries. This uses $2(r-1)$ bends. Use one increasing rational affine map to place the intervals on $P_A$ strictly inside the strip. Join consecutive intervals of each vertex below $P_A$ by going down, across the gap, and back up, as illustrated for $P_u$ in Fig.~\ref{fig6}(a). Use a different negative height for each gap in the strip. Horizontal connections then lie on different rows, and vertical connections lie in different columns since all interval endpoints are distinct. Connections of different vertices can cross only at points and add no adjacencies. Each vertex path runs from left to right without returning to an earlier column. Its detours lie in disjoint gaps, so it is simple. There are at most $d-1$ gaps and hence at most $4(d-1)\leq k$ bends.
		
		\par At the rank for $uv$, only $P_A,P_{Q_j},P_u,P_v$ cover the interior of the reserved interval. Choose a small open rectangle there that avoids all interval endpoints and meets only the four collinear portions. Take disjoint rectangles for different edges, all inside the strip and below the lowest positive level of the paths $P_{Z_i}$. Draw the gadget of Lemma~\ref{lem4.6} in each rectangle. Fig.~\ref{fig6}(b) shows the gadget for $uv$ when $k=4$. This gives exactly the required adjacencies within each copy. The strips keep the nonglobal paths of distinct copies disjoint. Choose rational coordinates and scale them to the integer grid.
	\end{proof}

	\begin{proof}[Theorem~\ref{thm4.1}]
		\par Apply the reduction in the proof of Theorem~\ref{thm4.2}(i) with $d=1+\lfloor k/4\rfloor$. The resulting graph $H_d(\lambda)$ is bipartite and has no isolated vertices, so Theorem~\ref{thm4.3} applies. A cubic graph on $n$ vertices has $3n/2$ edges, and every replacement has constant size for fixed $k$. The resulting graph $R_k(H_d(\lambda))$ therefore has $O(n)$ vertices and edges. Lemma~\ref{lem2.1} gives membership in NP.
	\end{proof}
	
	\section{Maximum clique}
	
	\par Given the paths, we ask whether at least $t$ of them pairwise share grid edges. We reduce from \textsc{Independent Set}, which is NP-complete by taking complements in \textsc{Clique}~\cite{karp1972reducibility}. Let $G$ have $n$ vertices and $m$ edges, and let $S_4(G)$ be the graph obtained by subdividing each edge four times. Write $X_i$ for the vertex corresponding to vertex $i$ of $G$. Give each edge of $G$ either orientation. An edge $e$ from $u$ to $v$ then gives the path
	\begin{equation}\label{eq1}
		X_u - A_e - B_e - C_e - D_e - X_v.
	\end{equation}
	Distinct edges have disjoint sets of internal vertices. Francis et al.~\cite{francis2015maximum} used the complements of these subdivisions to prove hardness for maximum clique in $2$-interval graphs. Here we give a grid representation of each complement in which every path has exactly three bends.
	
	\begin{lemma}\label{lem5.1}
		For every graph $G$ with $m$ edges, $\alpha(S_4(G))=2m+\alpha(G)$.
	\end{lemma}
	\begin{proof}
		\par Fix $T\subseteq V(G)$ and require that the original vertices of $S_4(G)$ chosen for the independent set be exactly $\{X_i:i\in T\}$. If at most one end of $e$ is in $T$, the available internal vertices of~\eqref{eq1} form a path on three or four vertices. A largest independent set of either path has size two. If both ends are in $T$, only $B_e$ and $C_e$ are available, and we may choose one of them. Choices on distinct edges do not affect one another. Therefore
		\[
		\alpha(S_4(G))=2m+\max_{T\subseteq V(G)}\bigl(|T|-|E(G[T])|\bigr).
		\]
		Choosing one endpoint of each edge of $G[T]$ and deleting all chosen vertices leaves an independent set of size at least $|T|-|E(G[T])|$. Thus the maximum in the display is at most $\alpha(G)$. A maximum independent set of $G$ attains equality.
	\end{proof}
	
	\begin{lemma}\label{lem5.2}
		Given a graph $G$, a polynomial-time algorithm constructs an EPG representation of $\overline{S_4(G)}$ in which every path has exactly three bends.
	\end{lemma}
	\begin{proof}
		\par If $n=0$, use the empty family of paths. Otherwise, number the vertices from $1$ to $n$ and the edges from $1$ to $m$. For each vertex $i$, put 
		\[
		L_i=2(m+2)i,\quad U_i=L_i+2(m+1),\quad I_i=[L_i,U_i].
		\]
		Consecutive intervals have a gap of length two. For an edge $e$ from $u$ to $v$, use its number $e$ to define 
		\[
		p_e=L_u+2e\text{ and }q_e=L_v+2e.
		\]
		We have $p_e\in I_u$ and $q_e\in I_v$. Edges with the same tail have different numbers, while different tails have disjoint intervals. Hence the $p_e$ are distinct. The same holds for the $q_e$ at the heads. Set $M=10(U_n+2)$. The numbers $L_i,U_i,p_e,q_e$ are positive even integers less than $M/10$.
		
		\par Let $P(a,b,c,d,f,g)$ be the grid path through $(a,b)$, $(c,b)$, $(c,d)$, $(f,d)$ and $(f,g)$, in that order. Use each vertex name also for its path. For $p=p_e$ and $q=q_e$, take
		\[
		\begin{aligned}
			X_i &= P(0,0,2M+L_i,4M,0,3M+U_i),\\
			A_e &= P(2M+p,0,3M,2M-p,0,3M+p),\\
			B_e &= P(2M+p,0,M+q,M-q+1,0,2M-p),\\
			C_e &= P(M+q,0,0,M-q,3M,3M+q),\\
			D_e &= P(2M+q,4M,3M,3M+q,0,M-q).
		\end{aligned}
		\]
		Each path has four segments of positive length. Its horizontal segments lie on different rows, and its vertical segments lie on different columns. The first and last segments are also disjoint. For $A_e,B_e,D_e$, the last segment is to the left of the first. For $C_e$, it is to the right, and for $X_i$, it is above the first. Hence each path is simple and has exactly three bends.
		
		\par Write $R\sim S$ when two paths share a grid edge. On a common grid line, two segments share a grid edge exactly when their coordinate intervals overlap in positive length. For $X_i$ and $A_e$, this can occur on two lines. On $y=0$ they overlap when $p_e<L_i$, and on $x=0$ they overlap when $p_e>U_i$. For $D_e$ and $X_i$, the same tests apply with $q_e$ in place of $p_e$ and $y=4M$ in place of $y=0$. Thus, for an edge $e$ from $u$ to $v$,
		\[
		X_i\not\sim A_e \iff p_e\in I_i \iff i=u,\qquad
		D_e\not\sim X_i \iff q_e\in I_i \iff i=v.
		\]
		
		\par Next consider the internal vertices in~\eqref{eq1} for edges $e$ and $j$, which may coincide. For $A_e$ and $B_j$, the segments on $y=0$ overlap when $p_j>p_e$, and those on $x=0$ overlap when $p_j<p_e$. These are the only possible overlaps. For $C_e$ and $D_j$, the only possible overlaps are on $x=3M$ when $q_e>q_j$ and on $x=0$ when $q_e<q_j$. In each case the paths share a grid edge exactly when $e\ne j$.
		
		\par For $B_e$ and $C_j$, the segments on $y=0$ overlap when $q_j>q_e$. On $x=0$, the segments have coordinate intervals $[M-q_e+1,2M-p_e]$ and $[0,M-q_j]$. They overlap in positive length when $q_j<q_e-1$. Both parameters are even, so this holds exactly when $q_j<q_e$. The other horizontal segments lie on rows of opposite parity, and the other vertical segments lie on different positive columns. Thus $B_e\sim C_j$ exactly when $e\ne j$.
		
		\par For the remaining pairs, let $h(y,s)$ denote the unit edge from $(s,y)$ to $(s+1,y)$, and let $v(x,s)$ denote the unit edge from $(x,s)$ to $(x,s+1)$. For each pair of types below, all paths of either type contain the indicated edge by the coordinate formulas.
		\[
		\begin{aligned}
			X,B&: h(0,2M-1),\quad X,C: h(0,0),\quad A,C: v(3M,M),\\
			A,D&: v(0,2M),\quad B,D: v(0,M).
		\end{aligned}
		\]
		These edges also give all adjacencies within each type. In particular, every $X_i$ contains $h(0,0)$ even if $m=0$.
		
		\par The only nonadjacent pairs of distinct paths are now the consecutive vertices in~\eqref{eq1} for each edge $e$. The $n+4m$ paths therefore represent $\overline{S_4(G)}$. Their integer coordinates lie between $0$ and $4M$, with $M=O((n+1)(m+1))$, so the construction takes polynomial time.
	\end{proof}
	
	\begin{theorem}\label{thm5.1}
		Given a $B_3$-EPG representation and an integer $t$, deciding whether the represented graph has a clique of size at least $t$ is NP-complete, even when every path has exactly three bends.
	\end{theorem}
	\begin{proof}
		\par For an instance $(G,\ell)$ of \textsc{Independent Set}, construct the paths in Lemma~\ref{lem5.2} and set $t=2m+\ell$. By Lemma~\ref{lem5.1}, $\omega(\overline{S_4(G)})=\alpha(S_4(G))=2m+\alpha(G)$. Thus a clique of size at least $t$ exists exactly when $\alpha(G)\geq\ell$. A certificate lists at least $t$ distinct vertex indices. We can check in polynomial time that the indices are valid and distinct and that the paths for every pair of indices share a grid edge. Thus the problem belongs to NP. Finding a maximum clique is NP-hard as its size decides the threshold problem.
	\end{proof}
	
	\begin{corollary}\label{cor5.1}
		Finding a maximum clique is APX-hard even when an EPG representation is given and every path has exactly three bends.
	\end{corollary}
	\begin{proof}
		\par Francis et al.~\cite{francis2015maximum} observed that finding a maximum clique in $\overline{S_4(G)}$ is APX-hard even when $G$ is cubic. Given a graph $F$ in this family, take its complement. The degree-three vertices of $\overline{F}$ are exactly the original vertices of $G$. Each edge of $G$ corresponds to a path between two of these vertices with four internal vertices of degree two. Following these paths recovers $G$ and identifies the four subdivision vertices on each edge.
		
		\par Apply Lemma~\ref{lem5.2} to $G$, keeping the labels of the vertices of $F$. This gives an EPG representation of $F$ in polynomial time, with exactly three bends on every path. A clique in $F$ corresponds to a set of paths of the same size that pairwise share grid edges, and every such set gives a clique in $F$. Thus the reduction preserves both the size of every solution and the optimum, so it preserves every approximation ratio.
	\end{proof}
	
	\section{Conclusion}
	
	\par For three bends, we partition the vertices according to whether the unique marker segment $I_v$ sharing a grid edge with $P_A$ is horizontal or vertical in the copy selected in Lemma~\ref{lem3.3}. The two resulting sets each induce a caterpillar forest. For $k\geq4$, interval number enters through the bend count. A path needs four bends to leave a grid line after one segment and return along another, and four bends suffice.
	
	\par When the paths are given and each has exactly three bends, \textsc{Clique} is NP-complete and finding a maximum clique is APX-hard. Thus maximum clique on these representations has no polynomial-time approximation scheme unless $\mathrm{P}=\mathrm{NP}$.

	\vspace{6mm}
	\noindent\textbf{Acknowledgements} This work was funded in part by the National Natural Science Foundation of China (Grant No. 12671410).
	
	\vspace{2mm}
	\noindent\textbf{Data Availability} No datasets were generated or analyzed in this study.
	
	\vspace{2mm}
	\noindent\textbf{Conflict of interest} The authors have no relevant financial or non-financial interests to disclose.

\end{document}